\documentclass[
  aps,prl,reprint,floatfix,
  superscriptaddress,nofootinbib
]{revtex4-2}

\usepackage[normalem]{ulem}
\usepackage{dcolumn}
\usepackage{graphicx}
\usepackage{array}
\usepackage{multirow}
\usepackage[nice]{nicefrac}
\usepackage{float}

\usepackage{amsmath,amssymb,amsfonts,bm}
\usepackage{slashed}
\usepackage{bbold}
\usepackage{MnSymbol}
\usepackage{physics}
\allowdisplaybreaks

\usepackage{tikz}
\usepackage[dvipsnames]{xcolor}
\usepackage[colorlinks=true,linkcolor=blue,citecolor=blue,filecolor=blue,urlcolor=blue]{hyperref}
\usepackage{orcidlink}

\begin{document}

\title{Neural quantum states for atomic nuclei and neutron matter\\
with high-resolution interactions}

\begin{abstract}
We introduce a neural quantum state ansatz for nuclei and neutron matter interacting through high-resolution potentials.
We generalize the neural quantum state wave function to a superposition of antisymmetric pairing states, where an attention-based neural network makes each pair amplitude depend on the other nucleons.
This structure allows us to treat the full chiral three-nucleon force in finite nuclei.
Using variational Monte Carlo, we obtain upper bounds on the ground-state energies for the Argonne AV6$'$ and AV8$'$ potentials and for local chiral interactions at next-to-next-to-leading order. 
For $A\leq4$, our energies agree with Green's function Monte Carlo benchmarks to better than 1\%, while for $^6$Li they lie below the corresponding central values from auxiliary-field diffusion Monte Carlo (AFDMC). In neutron matter, where spin--orbit forces make the AFDMC sign problem severe, our variational energies for AV8$'$ approach the unconstrained AFDMC results. 
These advances provide an accurate variational treatment of high-resolution nuclear forces without imaginary-time propagation or a path constraint.

\end{abstract}

\author{Jose M. Munoz\,\orcidlink{0000-0001-7740-2866}}
\email{josemm@mit.edu}
\affiliation{Massachusetts Institute of Technology, Cambridge, Massachusetts, USA}

\author{Andrea Di Donna\,\orcidlink{0009-0005-9871-9316}}\email{andrea.didonna@unitn.it}\affiliation{Dipartimento di Fisica, University of Trento, Via Sommarive 14, I-38123 Povo, Trento, Italy}\affiliation{INFN-TIFPA Trento Institute of Fundamental Physics and Applications, Trento, Italy}

\author{Antoine Belley\,\orcidlink{0000-0002-0088-9714}}
\email{abelley@uw.edu}
\affiliation{Massachusetts Institute of Technology, Cambridge, Massachusetts, USA}
\affiliation{Institute for Nuclear Theory, University of Washington, Seattle, WA 98195-1550, USA}

\author{Ronald F. Garcia Ruiz\,\orcidlink{0000-0002-2926-5569}}
\email{rgarciar@mit.edu}
\affiliation{Massachusetts Institute of Technology, Cambridge, Massachusetts, USA}
\author{Alessandro Lovato\,\orcidlink{0000-0002-2194-4954}}
\email{lovato@anl.gov}
\affiliation{INFN-TIFPA Trento Institute of Fundamental Physics and Applications, Trento, Italy}
\affiliation{Physics Division, Argonne National Laboratory, Argonne, Illinois, USA}
\affiliation{Computational Science (CPS) Division, Argonne National Laboratory, Argonne, Illinois, USA}
\affiliation{Instituto de Física Corpuscular (IFIC), Consejo Superior de Investigaciones Científicas (CSIC) and Universidad de Valencia, Valencia, Spain}

\author{Noemi Rocco\,\orcidlink{0000-0002-7150-7322}}
\email{rocco@csic.uv.es}
\affiliation{Instituto de Física Corpuscular (IFIC), Consejo Superior de Investigaciones Científicas (CSIC) and Universidad de Valencia, Valencia, Spain}
\affiliation{Theoretical Physics Department, Fermi National Accelerator Laboratory, Illinois, USA}

\maketitle

\textbf{Introduction.}--- Understanding how the properties of nuclei and neutron-star matter emerge from interacting protons and neutrons requires accurate and efficient solutions of the many-body Schr\"odinger equation~\cite{Carlson:2014vla,Hergert:2020bxy}. For high-resolution phenomenological and chiral effective field theory (EFT) interactions, these solutions must capture nuclear dynamics across length scales, from short-range and tensor correlations to $\alpha$ clustering and collective motion~\cite{Miller:2020eyc}. Even small discrepancies in these correlations can determine whether a nucleus is stable against breakup into lighter fragments.

Continuum quantum Monte Carlo (QMC) complements \textit{ab initio} approaches based on harmonic-oscillator expansions~\cite{Bonaiti:2025bsb,Li:2025exk,Xu:2026ebs} and nuclear lattice effective field theory~\cite{Lee:2025req}. It can treat both short- and long-range correlations without softening high-resolution nuclear interactions~\cite{Carlson:2014vla,Lynn:2019rdt,Gandolfi:2020pbj}. Green's function Monte Carlo (GFMC) provides accurate benchmarks through $A\simeq12$, but the dimension of its explicit spin--isospin basis grows exponentially with $A$. Auxiliary-field diffusion Monte Carlo (AFDMC) samples spin and isospin, allowing calculations of larger nuclei and nuclear matter. Sign and phase cancellations during AFDMC propagation can be particularly severe in neutron matter when the spin--orbit interaction is treated nonperturbatively~\cite{Piarulli2020PNMBenchmarks}. A path constraint controls these cancellations, but the resulting energy depends on the trial wave function and need not be an upper bound on the ground-state energy. Releasing the constraint reduces this bias at the cost of rapidly increasing statistical noise~\cite{Lonardoni:2018nob,Piarulli2020PNMBenchmarks}.

Variational Monte Carlo optimizes a neural quantum state (NQS) directly, without imaginary-time propagation~\cite{Carleo:2016svm, Lovato:2026erx}. The energy expectation value, estimated by sampling $|\Psi|^2$, is an upper bound on the ground-state energy. With interactions inspired by pionless effective field theory, NQS calculations that sample spin and isospin have described nuclei up to $A=58$~\cite{Fore:2026spn} and low-density matter in periodic boxes containing up to $42$ nucleons~\cite{Fore:2022ljl,Fore:2024exa}. For high-resolution interactions, neural wave functions have yielded variational energies close to GFMC benchmarks in light nuclei~\cite{Wen:2025mlq,Yang:2025rcx} and served as trial states for GFMC calculations of neutron--$\alpha$ scattering~\cite{Yang:2025mhg}. These high-resolution calculations retained the full spin--isospin basis, whose dimension grows exponentially with $A$.

\begin{figure*}[!tbp]
\centering
\includegraphics[width=\textwidth]{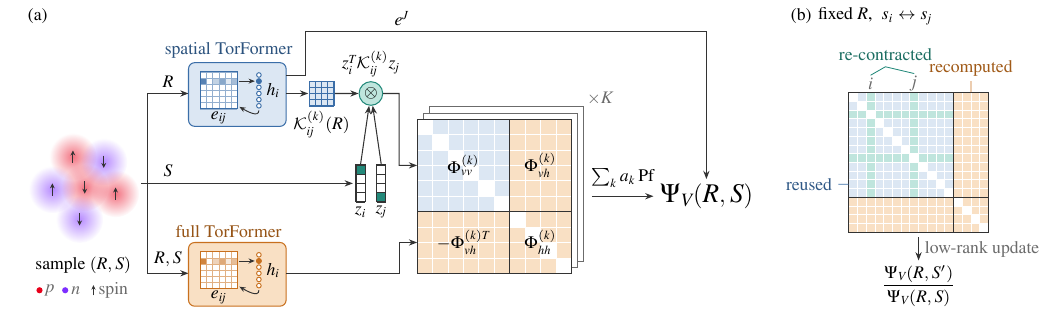}
\caption{Schematic of the MHP ansatz. (a) The pairing matrices
$\mathcal K_{ij}^{(k)}$ depend only on the positions and are contracted
with the spinors $z_i$ and $z_j$. The hidden
blocks depend on both positions and spins. (b) When $S'$ differs from
$S$ by $s_i\leftrightarrow s_j$, only rows and columns $i$ and $j$ of
$\Phi_{vv}^{(k)}$ and the hidden blocks change, and the ratio
$\Psi_V(R,S')/\Psi_V(R,S)$ follows from a low-rank update.}
\label{fig:mhp}
\end{figure*}

In this Letter, we remove this exponential cost while keeping the
high-resolution interactions. We sample the spin--isospin projections
together with the nucleon positions, as in Refs.~\cite{Lovato:2026erx,Fore:2026spn}. The Hamiltonian then couples each sampled configuration to many others, and the wave function must be evaluated for each. In finite nuclei, we construct the ansatz so that the spatial pairing matrices, the most expensive part of the network, depend only on the positions and are shared by all these terms; the corresponding Pfaffian ratios then follow from low-rank updates. As a result, the cost of the local energy, including the full chiral three-nucleon force, grows polynomially with the number of nucleons.
We combine neural backflow with a superposition of Pfaffians and hidden nucleons~\cite{Dai2026TorFormer,Lovato:2022tjh,Lovato:2026erx} to form the multi-hidden-Pfaffian (MHP) ansatz, in which the hidden nucleons increase the variational freedom without adding coordinates to sample. To optimize this wave function in the presence of tensor forces, we use blurred sampling~\cite{Wan:2026mwf} and an adaptive extension of the momentum-based SPRING method~\cite{Goldshlager2024SPRING}. For the four local chiral Hamiltonians with two- and three-nucleon interactions at next-to-next-to-leading order~\cite{Gezerlis:2013ipa,Gezerlis:2014zia,Lynn:2015jua,Lynn:2017fxg}, our energies for $A\leq4$ lie within 1\% of the available GFMC benchmarks. For $^6$Li, our energies lie below the corresponding AFDMC central values. Finally, we compute the energy per particle as a function of density for $14$ neutrons in a periodic box using Argonne and local chiral two-nucleon potentials.

\textbf{Methods.}--- We model the interactions among point-like nucleons with the
nonrelativistic Hamiltonian
$H=-\frac{\hbar^2}{2m}\sum_i\nabla_i^2+\sum_{i<j}v_{ij}+\sum_{i<j<k}V_{ijk}$,
where $m$ is the nucleon mass and the potentials $v_{ij}$ and $V_{ijk}$
describe the two- and three-nucleon interactions, respectively.
For the chiral calculations, we use local interactions up to
next-to-next-to-leading order (N$^2$LO)~\cite{Gezerlis:2013ipa,Gezerlis:2014zia},
including the two-pion-exchange, one-pion--contact, and contact
contributions to the three-nucleon force~\cite{Lynn:2015jua,Lynn:2017fxg}.
We consider the coordinate-space cutoffs $R_0=1.0$ and $1.2$~fm, the
$D2$ form of the one-pion--contact term, and two forms of the contact
term, $E_\tau$ and $E_{\mathbb 1}$~\cite{Lynn:2017fxg,Lonardoni:2018nob}.
The two-nucleon interaction includes tensor and spin--orbit terms,
and we include the Coulomb repulsion between finite-size protons.
In neutron matter we use the chiral N$^2$LO two-nucleon interactions
without three-nucleon forces, together with the Argonne AV6$'$ and
AV8$'$ potentials~\cite{Wiringa:2002ja}.

Let $X=(x_1,\ldots,x_A)\equiv(R,S)$ denote the configuration of the
$A$ nucleons, with $x_i=(\bm r_i,\bm s_i)$.
The spin--isospin projections $\bm s_i=(s_i^z,t_i^z)$ take the values
$\pm1$, with $t_i^z=+1$ for protons.
Translational invariance is enforced by using intrinsic coordinates
$\bm q_i=(\bm r_i-\bm R_{\mathrm{CM}})/\ell_A$, where
$\bm R_{\mathrm{CM}}=A^{-1}\sum_i\bm r_i$ and $\ell_A$ is a fixed
length used to scale the network inputs.
We enforce antisymmetry through Pfaffians, which generalize Slater
determinants from single-particle orbitals to pairing orbitals, i.e.,
wave functions of pairs of nucleons~\cite{Fore:2026spn}. Following the hidden-nucleon
approach~\cite{Moreno:2021jas,Lovato:2022tjh}, we augment each Pfaffian
matrix with $A_h$ hidden nucleons, additional fermionic degrees of
freedom whose orbitals depend on the visible nucleons and which are not
sampled, and take a linear combination of $K$
such Pfaffians, which gives the MHP ansatz sketched in
Fig.~\ref{fig:mhp}(a),
\begin{equation}
\begin{aligned}
 \Psi_V^{(\pi)}(X;\bm p)
 &=\mathcal P_\pi\!\left[
 G(R)e^{J(R;\bm p)}\sum_{k=1}^{K}a_k\operatorname{Pf}
 \Phi^{(k)}(X;\bm p)\right],\\
 \Phi^{(k)}&=
 \begin{pmatrix}
 \Phi_{vv}^{(k)}&\Phi_{vh}^{(k)}\\
 -\Phi_{vh}^{(k)T}&\Phi_{hh}^{(k)}
 \end{pmatrix}.
\end{aligned}
\label{eq:m2-state}
\end{equation}
The blocks $\Phi_{vv}^{(k)}$, $\Phi_{vh}^{(k)}$, and $\Phi_{hh}^{(k)}$
contain the pairing orbitals among visible nucleons, between visible
and hidden nucleons, and among hidden nucleons, with dimensions
$A\times A$, $A\times A_h$, and $A_h\times A_h$, where $A+A_h$ is even.
All $K$ Pfaffians share the complex, permutation-invariant Jastrow
factor $e^{J}$ and the Gaussian confinement
$G(R)=\exp[-c\sum_i|\bm q_i|^2]$.
The coefficients $a_k$ and the Pfaffian matrices are complex functions
of the real variational parameters $\bm p$.
We enforce parity $\pi=\pm1$ by symmetrizing,
$\mathcal P_\pi f(R,S)=f(R,S)+\pi f(-R,S)$.
\begin{figure*}[!tbp]
\centering
\includegraphics[width=\textwidth]{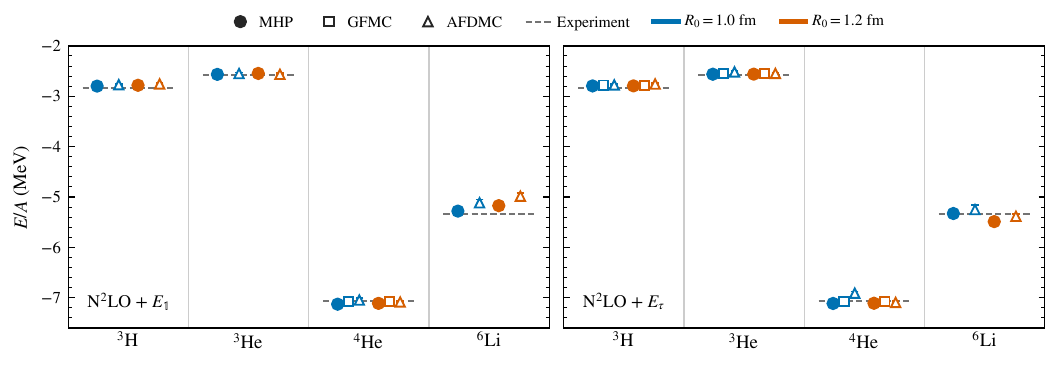}
\caption{Ground-state energy per nucleon of $^3$H, $^3$He, $^4$He, and $^6$Li for the local chiral N$^2$LO two- and three-nucleon interactions with the $E_{\mathbb{1}}$ (left) and $E_\tau$ (right) forms of the three-nucleon contact term. MHP results (filled circles) are compared with GFMC (open squares) and AFDMC (open triangles) for the same strong interactions. The $^6$Li triangles show the unconstrained AFDMC energies~\cite{Lonardoni:2018nob}. Blue and orange denote $R_0=1.0$ and $1.2$~fm, respectively. Dashed lines indicate the experimental values~\cite{Wang:2021xhn}. Table~\ref{tab:nuclei-comparison} gives the numerical results and benchmark sources.}
\label{fig:light-nuclei}
\end{figure*}

We write the visible pairing orbitals in spinor form.
For each nucleon, we represent its spin--isospin state by a
four-component unit spinor $z_i=z(\bm s_i)$ in the basis
\mbox{$(p\uparrow,n\uparrow,p\downarrow,n\downarrow)$}, and define
\begin{equation}
\begin{aligned}
 \phi_{ij}^{(k)}(X)
 &\equiv(\Phi_{vv}^{(k)})_{ij}
 =z_i^T\mathcal K_{ij}^{(k)}(R)z_j,\\
 \mathcal K_{ji}^{(k)}(R)&=-\mathcal K_{ij}^{(k)T}(R).
\end{aligned}
\label{eq:m2-pair}
\end{equation}
The complex $4\times4$ pairing matrix $\mathcal K_{ij}^{(k)}$ holds one
amplitude for each spin--isospin state of the pair and depends on the
positions of all nucleons through the backflow described below.
Contracting it with $z_i$ and $z_j$ picks out the amplitude for the
sampled spin--isospin state. With no hidden nucleons, each $z_i$
appears exactly once in every term of the Pfaffian expansion, so the
wave function is linear in each $z_i$.

As in Ref.~\cite{Fore:2026spn}, we improve the flexibility of the ansatz
with a backflow transformation, so that each pairing orbital depends on
the positions of all nucleons. The backflow features are computed with
networks inspired by the TorFormer architecture~\cite{Dai2026TorFormer},
in which nucleon and pair features update each other over several
layers. The pairing matrices and the Jastrow factor use a spatial
TorFormer that takes only the positions as input, so
$\mathcal K_{ij}^{(k)}$ does not depend on the spins. The hidden blocks
use a full TorFormer that also takes the spins as input, and therefore
depend nonlinearly on $S$ (see End Matter for additional details on the architecture).

Because $\mathcal K_{ij}^{(k)}$ does not depend on the spins, the spatial TorFormer is evaluated once per spatial configuration, and its output is reused for all spin--isospin configurations connected to the sampled one by the Hamiltonian. For each of them, only the hidden blocks are recomputed, and the ratio of Pfaffians follows from a low-rank update. As a result, for the N$^2$LO interaction at $R_0=1.0$~fm with the full three-nucleon force, the measured time per optimization step scales approximately as $A^{3.2}$ over $12\leq A\leq48$ with 128 walkers on four GPUs (see End Matter).

We sample the nucleon positions and spin--isospin projections with the Metropolis--Hastings algorithm. To control fluctuations in the estimated energy and its gradient in the presence of tensor forces, we use blurred sampling with reweighting~\cite{Wan:2026mwf}. The parameters are updated with an adaptive extension of the SPRING method~\cite{Goldshlager2024SPRING}, a variant of stochastic reconfiguration (SR)~\cite{Sorella2005PRB} that retains a
memory of the previous update, with RMSProp-based regularization~\cite{Fore:2026spn}. Details are given in End Matter.

For neutron matter, we use a linear combination of $K=6$ Pfaffians
with periodic boundary conditions in a cubic box of side
$L=(A/\rho)^{1/3}$, where $\rho$ is the number density. Here the
backflow is a full TorFormer with periodic input features, and its
outputs enter the pairing orbitals and the Jastrow factor without the
spinor form of Eq.~\eqref{eq:m2-pair}. As a benchmark, we compare this
parametrization with a message-passing neural-network (MPNN)
backflow~\cite{Fore:2026spn}, which yields higher energies at all densities (see Tables~\ref{tab:neutron-matter} and~\ref{tab:neutron-matter-av8-images}
of the Supplemental Material).

\textbf{Results.}---
In Fig.~\ref{fig:light-nuclei}, we compare the MHP ground-state energies per nucleon of $^3$H, $^3$He, $^4$He, and $^6$Li with the available GFMC and AFDMC results. We consider both cutoffs of the N$^2$LO two- and three-nucleon interactions and both forms of the three-nucleon contact term. For the three- and four-nucleon systems, the MHP energies differ from the GFMC benchmarks by less than 1\%. The isoscalar Coulomb approximation used in the chiral GFMC calculations may contribute to these differences. In a separate AV8$'$ benchmark for $^3$He, evaluating the GFMC energy with the finite-size $pp$ Coulomb interaction used in MHP reduces the total energy difference from $0.11$ to $0.01$~MeV (Table~\ref{tab:nuclei-comparison}). For all four chiral interactions, the $^6$Li MHP energies lie well below the constrained-path AFDMC results and below the central values of the unconstrained estimates~\cite{Lonardoni:2018nob}. The corresponding radii and energy variances are given in the Supplemental Material.

\begin{figure*}[tbp]
\centering
\includegraphics[width=0.93\textwidth]{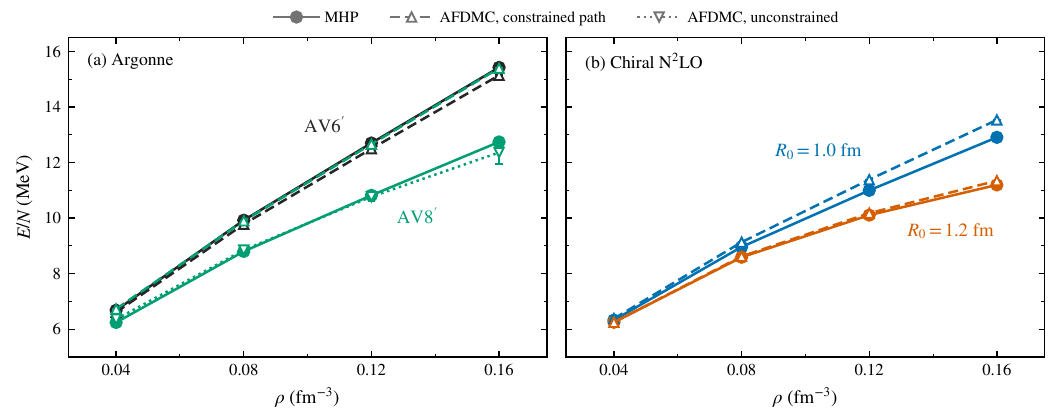}
\caption{
Energy per particle of 14 neutrons in a periodic box as a function of density, with interactions summed over neighboring boxes, for (a) the Argonne AV6$'$ and AV8$'$ potentials and (b) the local chiral N$^2$LO two-nucleon interactions at $R_0=1.0$ and 1.2~fm. MHP results (filled circles, solid lines) are compared with constrained-path (CP, open up-triangles, dashed lines) and, for AV8$'$, unconstrained (UC, open down-triangles, dotted lines) AFDMC calculations~\cite{Piarulli2020PNMBenchmarks}. Colors denote the interaction. 
}
\label{fig:neutron-matter}
\end{figure*}

Pure neutron matter provides a demanding test of spin--orbit
correlations. In Fig.~\ref{fig:neutron-matter}, we show the energy per
particle of 14 neutrons in a periodic box for the Argonne AV6$'$ and
AV8$'$ potentials [panel~(a)] and the chiral N$^2$LO two-nucleon
interactions [panel~(b)], with interactions summed over neighboring
boxes. For AV6$'$, which lacks a spin--orbit term, the MHP energies
closely follow the AFDMC benchmarks across densities and improve upon
the MPNN backflow of Ref.~\cite{Fore:2026spn}.

For AV8$'$, the MHP energy lies below the constrained-path AFDMC energy at all four densities. The difference grows from $0.48$~MeV
per neutron at $\rho=0.04$~fm$^{-3}$ to $2.65$~MeV per neutron at $\rho=0.16$~fm$^{-3}$. At the three highest densities, the MHP energies lie within the quoted uncertainties of the unconstrained AFDMC results. At the lowest density, the MHP energy is
$0.12$~MeV per neutron below the unconstrained estimate. At each density, releasing the AFDMC constraint for AV8$'$ required about $2\times10^6$ CPU-hours.
The corresponding MHP calculation required about 300 GPU-hours per density.
For the chiral N$^2$LO interactions, the energy gain over constrained-path AFDMC at $\rho=0.16$~fm$^{-3}$ is $0.63$~MeV per neutron for $R_0=1.0$~fm and $0.15$~MeV per neutron for
$R_0=1.2$~fm.

\textbf{Summary and outlook.}---
We have introduced an NQS ansatz suitable for modeling the quantum many-body wave functions of atomic nuclei and neutron matter, whose computational cost grows polynomially with the number of nucleons, even when the tensor and spin--orbit components of high-resolution potentials are treated nonperturbatively. The ansatz combines a superposition of Pfaffians, which naturally describe pairing correlations~\cite{Fore:2026spn}, with neural backflow~\cite{Dai2026TorFormer} and, in finite nuclei, hidden nucleons~\cite{Lovato:2022tjh}. This construction gives variational upper bounds on the ground-state energies of Argonne~\cite{Wiringa:2002ja} and local chiral Hamiltonians~\cite{Gezerlis:2013ipa,Gezerlis:2014zia} without imaginary-time propagation. In finite nuclei, we include the full chiral N$^2$LO three-nucleon force~\cite{Lynn:2015jua,Lynn:2017fxg}.

For the four chiral Hamiltonians with three-nucleon forces, the MHP energies for $A\leq4$ lie within $1\%$ of the available GFMC benchmarks. For $^6$Li, they lie below the central values of the unconstrained AFDMC results for all four interactions~\cite{Lonardoni:2018nob}. In neutron matter with AV8$'$, the MHP energies approach the unconstrained AFDMC results~\cite{Piarulli2020PNMBenchmarks}, capturing much of the attraction associated with spin--orbit correlations variationally. They lie below the constrained-path AFDMC estimates at all four densities, with a difference of about $2.7$~MeV per neutron at saturation density.

\textit{Ab initio} calculations of medium-mass nuclei often rely on softened interactions in a harmonic-oscillator basis~\cite{Bonaiti:2025bsb,Hu:2026cuf,Heinz:2026sim}. Continuum QMC calculations in this mass region would allow us to gauge how well high-resolution chiral-EFT Hamiltonians describe these nuclei. However, in the most recent AFDMC calculation of $^{40}$Ca with the AV6$'$ two-nucleon potential, the trial wave function used to impose the path constraint retained only linear terms in the operator-dependent pair correlations~\cite{Gandolfi:2014ewa}. Even for $^{16}$O with local chiral two- and three-nucleon forces, the sign problem limited unconstrained propagation to short imaginary times, requiring an extrapolation of the ground-state energy~\cite{Lonardoni:2018nob}. 
Our variational ansatz yields accurate ground-state energies for light nuclei without a path constraint. With a fixed number of walkers, the measured time per optimization step grows approximately as $A^{3.2}$ for $12\leq A\leq48$. These benchmarks put variational calculations of medium-mass nuclei with high-resolution two- and three-nucleon interactions within computational reach.

Beyond ground-state energies, the same wave functions give access to nuclear densities and momentum distributions~\cite{Lonardoni:2018sqo}. Electroweak applications range from electromagnetic response functions~\cite{Parnes:2025seu} to nuclear matrix elements for neutrinoless double-beta decay, which are sensitive to short-range nucleon correlations~\cite{Pastore:2017ofx,Weiss:2021rig,Todd:2026zla}.

A long-standing goal of nuclear theory is to identify a single Hamiltonian that fits nucleon--nucleon scattering data, reproduces the binding energies and radii of light and medium-mass nuclei~\cite{Ekstrom:2015rta,Jiang:2020the}, and yields an equation of state for neutron-star matter consistent with astrophysical observations~\cite{LIGOScientific:2018cki}. Combined with emulators for finite nuclei and nuclear matter~\cite{Belley:2025nkn,Jiang:2022oba}, the present approach offers a way to pursue this goal using the same high-resolution interaction and variational method in finite nuclei and neutron matter.

\section*{Acknowledgments}
A.~L.\ is supported by the U.S. Department of Energy, Office of Science, Office of Nuclear Physics, under Contract No.~DE-AC02-06CH11357, through the DOE Early Career Research Program, and through the STREAMLINE 2 Collaboration Award. A.~L.\ also acknowledges support from grant PID2023-147458NB-C21, funded by MICIU/AEI/10.13039/501100011033 and by the European Union through the European Regional Development Fund (ERDF). J.~M.~M., A.~B., and R.~F.~G.~R.\ acknowledge support from the MIT Generative AI Impact Consortium (MGAIC).

The authors thankfully acknowledge the computer resources at MareNostrum~5 and the technical support provided by the Barcelona Supercomputing Center (RES-FI-2026-1-0045). This work also used computing resources on the FASRC Cannon cluster, supported by the FAS Division of Science Research Computing Group at Harvard University. These resources were made available by the NSF AI Institute for Artificial Intelligence and Fundamental Interactions (\url{https://iaifi.org/}), which is supported by the National Science Foundation under Cooperative Agreement~PHY-2525568. We thank the Instituto de Física Corpuscular (IFIC, CSIC--UV) for access to Artemisa and for technical support. Artemisa is co-funded by the European Union through the 2014--2020 ERDF Operational Programme of the Comunitat Valenciana under project IDIFEDER/2018/048.
In this work, frontier models (Anthropic's Fable and Opus, and OpenAI's Astra) were used for efficient numerical debugging and prototyping, as well as proofreading and preparing diagrams. The authors assume full responsibility for the contents of this paper.

\bibliographystyle{apsrev4-2}
\bibliography{biblio}

\clearpage
\section*{End Matter}

\textbf{Backflow transformation.}---The pairing matrices, the hidden
blocks, and the Jastrow factor of Eq.~\eqref{eq:m2-state} depend on the
positions of all nucleons through backflow features, which we compute
with networks inspired by the TorFormer
architecture~\cite{Dai2026TorFormer}. These networks treat the nucleus
as a fully connected graph, with a feature vector $h_i$ for each nucleon
and $e_{ij}$ for each ordered pair, and update both over several layers
so that every nucleon and every pair receives information on the whole
configuration. We use two such networks with independent parameters.
The visible pairing matrices and the Jastrow factor are computed from
the spatial TorFormer, which takes only the nucleon positions as input,
so that $\mathcal K_{ij}^{(k)}$ depends only on $R$ and
$\Phi_{vv}^{(k)}$ is multilinear in the spinors $z_i$. The hidden blocks
are computed from the full TorFormer, which also takes the
spin--isospin coordinates as input.

The single-particle and pairwise input features are
\begin{equation}
\begin{aligned}
 &\text{spatial:} && v_i=\bm q_i, &&
 v_{ij}=\big[\bm q_{ij},\,|\bm q_{ij}|^2,\,\chi(\bm q_{ij})\big],\\
 &\text{full:} && v_i=[\bm q_i,\bm s_i], &&
 v_{ij}=\big[\bm q_{ij},\,|\bm q_{ij}|^2,\,\chi(\bm q_{ij}),\,\bm s_i,\,\bm s_j\big],
\end{aligned}
\end{equation}
where $\bm q_{ij}=\bm q_i-\bm q_j$, and $\chi$ contains Gaussian functions
of $|\bm q_{ij}|^2$ at three length scales multiplied by the Cartesian
harmonics of $\bm q_{ij}$. In neutron matter, we use only the full
TorFormer, with $v_i=\bm s_i$ and with $\bm q_{ij}$ replaced by
$\sin(2\pi\bm r_{ij}/L)$ and $\cos(2\pi\bm r_{ij}/L)$ of the
minimum-image separation. The initial features $h_i$ and $e_{ij}$ are
linear embeddings of $v_i$ and $v_{ij}$.

In each layer, the features of nucleon $i$ are updated with an
attention-weighted sum over the pairs $ij$,
\begin{gather}
 h_i\leftarrow h_i+W\bigoplus_a\sum_{j\neq i}\alpha_{ij,a}\,
 V_a\mathcal N(e_{ij}),\\
 \alpha_{ij,a}=\frac{e^{w_a\cdot\mathcal N(e_{ij})}}
 {\sum_{n\neq i}e^{w_a\cdot\mathcal N(e_{in})}},
\label{eq:m2-backflow}
\end{gather}
where $\mathcal N(x)=x/(\epsilon+|x|^2)^{1/2}$, $a$ labels the attention heads, and $\bigoplus$ denotes concatenation. In each head, the vector $w_a$ determines the weight $\alpha_{ij,a}$ that nucleon $i$ assigns to pair $ij$, and the matrix $V_a$ maps the pair feature to the contribution of each head.
The updated nucleon
features are then passed back to the pairs through a multilayer
perceptron, $(y_i,b_i,d_i)=f_h[\mathcal N(h_i)]$, as
\begin{equation}
 h_i\leftarrow h_i+y_i,\qquad
 e_{ij}\leftarrow e_{ij}+f_e[\mathcal N(e_{ij}+b_i+d_j)],
\end{equation}
with $f_e$ being a multilayer perceptron. The vectors $b_i$ and $d_j$ carry the features of nucleons $i$ and $j$ to the pair, so that the feature of pair $ij$ receives information on the environment of both nucleons.
Since the same maps act on every nucleon and pair, the
features are permutation equivariant, and after several layers each pair
feature depends on the positions of all nucleons.

After the last layer, the hidden features are concatenated with the
visible ones into
\begin{equation}
 g_i=[v_i,\mathcal N(h_i)],\qquad
 g_{ij}=[g_i,g_j,v_{ij},\mathcal N(e_{ij})],
\end{equation}
which enter both the pairing matrices and the Jastrow factor. Since
$g_{ij}$ is invariant under exchanges of the nucleons other than $i$ and
$j$, a permutation-invariant Jastrow factor follows from pooling over all
pairs. Its real and imaginary parts are given by Deep Sets
networks~\cite{Zaheer2017DeepSets} with logsumexp pooling.

The pairing matrices of Eq.~\eqref{eq:m2-pair} are
\begin{equation}
 \mathcal K_{ij}^{(k)}=\tfrac12\,D_i^{(k)T}\big[\mathcal M^{(k)}(g_{ij})
 -\mathcal M^{(k)}(g_{ji})^T\big]D_j^{(k)},
\label{eq:em-pairing}
\end{equation}
where $\mathcal M^{(k)}$ is a multilayer perceptron with complex
$4\times4$ output. The unitary matrix
$D_i^{(k)}=(1-iT_i^{(k)})(1+iT_i^{(k)})^{-1}$ is generated by
$T_i^{(k)}=\sum t^{(k)}_{\alpha\beta}(g_i)\,\sigma^\alpha\otimes\tau^\beta$,
which sums over the 15 generators of SU(4). It rotates the spin--isospin
basis of each nucleon according to its environment, and keeps
$\Phi_{vv}^{(k)}$ multilinear in the spinors.

Denoting by $\tilde h_i$ the final particle features of the full
TorFormer,
the rows of $\Phi_{vh}^{(k)}$ are multilayer-perceptron outputs of
$\tilde h_i$, and
$\Phi_{hh}^{(k)}=J_h+U^{(k)}-U^{(k)T}$, where $U^{(k)}$ is a strictly
upper-triangular function of $A^{-1}\sum_i\tilde h_i$, and $J_h$ is a
fixed skew-symmetric matrix with unit Pfaffian. Under a permutation $P$
of the nucleons, $\Phi_{vv}^{(k)}\to P\Phi_{vv}^{(k)}P^T$,
$\Phi_{vh}^{(k)}\to P\Phi_{vh}^{(k)}$, and $\Phi_{hh}^{(k)}$ is
unchanged, so that each Pfaffian acquires the factor $\det P$.

Both networks have four layers, each with its own parameters, four attention heads, and particle and pair feature dimensions of 128 and 32. The multilayer perceptrons have one hidden layer with GELU activation, and the linear maps $W$, $V_a$, and $w_a$ have no bias.
We use $K=6$ Pfaffians and
$A_h=4$ hidden nucleons ($A_h=5$ for $A=3$), for a total of 433{,}771
parameters for nuclei, which is independent of $A$. The same sizes and $K$ are
used in neutron matter, without hidden nucleons.

\textbf{Spin--isospin operators.}---For an operator $\mathcal O(R)$
acting on the spin--isospin coordinates, the local value is
\begin{equation}
 \mathcal O_L(R,S)=
 \sum_{S'\in\mathcal C_{\mathcal O}(S)}
 \langle S|\mathcal O(R)|S'\rangle
 \frac{\Psi_V(R,S')}{\Psi_V(R,S)},
\label{eq:m2-local}
\end{equation}
where $\mathcal C_{\mathcal O}(S)$ is the set of configurations $S'$
with $\langle S|\mathcal O(R)|S'\rangle\neq0$. The spatial TorFormer,
the pairing matrices, and the Jastrow factor are evaluated once for each
of the two terms ($R$ and $-R$) of the parity projection and shared by
all $S'$. Since $S'$ differs from $S$ in at most three nucleons, only
the corresponding rows and columns of $\Phi_{vv}^{(k)}$ change, and they
follow from Eq.~\eqref{eq:m2-pair} without evaluating the network. The
full TorFormer and the hidden blocks are recomputed for each $S'$, and
the ratio of Pfaffians is obtained from a low-rank update of the
Pfaffian matrix at $S$, whose rank grows with $A_h$ and not with $A$.

For the N$^2$LO three-nucleon force, the two-pion anticommutator and
$c_1$ terms, the one-pion--contact term, and the contact term reduce
exactly to effective two-body spin--isospin operators. As a result, they
connect $S$ to the same configurations as the two-nucleon interaction.
The two-pion commutator term contains cubic spin--isospin operators and,
in systems with both protons and neutrons, requires an explicit sum over
triplets. The kinetic and spin--orbit terms involve derivatives with
respect to the positions, which we compute with automatic
differentiation.

\textbf{Optimization.}---Expectation values are estimated with the Metropolis–Hastings algorithm, in which the spatial coordinates of all nucleons are updated with Gaussian moves. Since the tensor and spin–orbit interactions do not conserve the total spin projection $S_z$, the spin–isospin moves flip the spins of one or two nucleons, or exchange the isospins of a proton and a neutron and assign new spins to the pair. The walk thus explores all values of $S_z$ at fixed proton number. The local
energy contains the ratios $\Psi_V(R,S')/\Psi_V(R,S)$ of
Eq.~\eqref{eq:m2-local}, between the sampled spin--isospin
configuration and those connected to it by the Hamiltonian. With tensor
forces, these ratios can become very large where $\Psi_V(R,S)$ is
small, which leads to heavy-tailed estimates of the energy and its
gradient~\cite{Wan:2026mwf}. To avoid this problem, we use blurred
sampling~\cite{Wan:2026mwf}. After each Metropolis walk, every sample
is moved with a small probability to one of its connected spin--isospin
configurations, and the resulting bias is removed by reweighting.

The parameters are updated with the SPRING
method~\cite{Goldshlager2024SPRING}, which extends stochastic
reconfiguration~\cite{Sorella2005PRB} by including the previous update
in the determination of the current one,
\begin{equation}
 (\operatorname{Re}\mathcal S+\varepsilon D)\,\delta\bm p_t
 =-\eta\,\bm g+\mu\,\varepsilon D\,\delta\bm p_{t-1}.
\label{eq:em-spring}
\end{equation}
Here $\bm g$ is the energy gradient, $\mathcal S$ is the SR matrix, and
$D$ is an RMSProp-style diagonal regularization~\cite{Fore:2026spn}.
For $\mu=0$, the update reduces to the SR scheme of
Ref.~\cite{Fore:2026spn}. Since fixed values of $\varepsilon$ and $\mu$
can either slow down the optimization or make it unstable, we adjust
both at each step according to the fidelity between the updated state
and the imaginary-time-evolved state $[1-2\eta(H-E_V)]\Psi_V$. Updates
for which this fidelity is low are rejected.

\begin{figure}[tbp]
\centering
\includegraphics[width=\columnwidth]{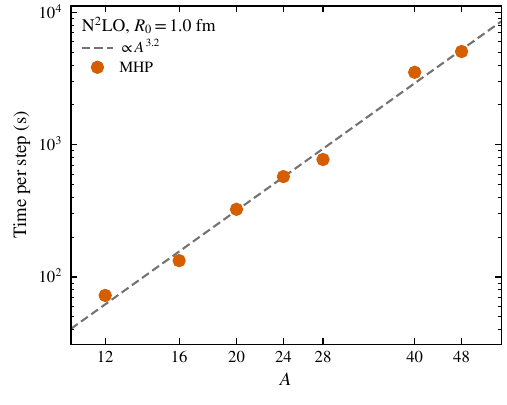}
\caption{Time per optimization step as a function of the mass number
$A$, for the N$^2$LO interaction at $R_0=1.0$~fm with the
three-nucleon force and 128 walkers on four NVIDIA H200 GPUs. The
dashed line is a power-law fit.}
\label{fig:scaling}
\end{figure}

\textbf{Computational scaling.}---In larger nuclei, the cost of an
optimization step is dominated by the local energy, since the number of
configurations $S'$ in Eq.~\eqref{eq:m2-local} grows as $A^2$ for the
two-body operators. These configurations share the visible pairing
matrices, so that each of them requires only a low-rank update of the
Pfaffian and a new evaluation of the hidden blocks.
Figure~\ref{fig:scaling} shows the resulting time per optimization step
for nuclei from $^{12}$C to $^{48}$Ca, with the N$^2$LO interaction at
$R_0=1.0$~fm and the three-nucleon force. It grows approximately as
$A^{3.2}$, similar to the scaling in Ref.~\cite{Fore:2026spn}
for pionless interactions.

A superposition of six Pfaffians with MPNN or TorFormer backflow lacks
the spinor structure of Eq.~\eqref{eq:m2-pair}, and each configuration
$S'$ then requires a full Pfaffian evaluation. These ans\"atze are
faster in light nuclei, but for $^{48}$Ca they exceed the GPU memory.

\clearpage
\onecolumngrid
\section*{Supplemental Material}
\setcounter{table}{0}
\setcounter{figure}{0}
\setcounter{equation}{0}
\renewcommand{\thetable}{S\arabic{table}}
\renewcommand{\thefigure}{S\arabic{figure}}
\renewcommand{\theequation}{S\arabic{equation}}
\renewcommand{\theHtable}{S\arabic{table}}
\renewcommand{\theHfigure}{S\arabic{figure}}
\renewcommand{\theHequation}{S\arabic{equation}}

\newcommand{\missingref}{\textcolor{red}{[ref]}}
\newcommand{\na}{\textemdash}

\textit{Conventions.}---Energies are in MeV and energy variances in
MeV$^2$. $\sigma_E^2$ is the untrimmed variance of the local energy.
Nuclear energies are total energies. Neutron-matter energies are per
neutron, while the corresponding variances are those of the total
energy of the box. Numbers in parentheses are uncertainties in the
last quoted digits, given to at most two significant digits. A dash
indicates that no value is available or that the entry does not apply.
$E_{\mathbb 1}$ and $E_\tau$ denote the two forms of the contact term
in the N$^2$LO three-nucleon (3N) force, which uses the $D2$ form of
the one-pion--contact term throughout.

\begin{table*}[htbp]
\caption{Ground-state energies and energy variances of finite nuclei
obtained with the MHP ansatz. GFMC and AFDMC energies are shown for
comparison. All energies include the Coulomb interaction and are given
in MeV. Variances are in MeV$^2$. The quoted GFMC and AFDMC
uncertainties are statistical and exclude EFT truncation errors.}
\label{tab:nuclei-comparison}
\small
\begin{ruledtabular}
\begin{tabular}{cccccccc}
Nucleus & Interaction & $R_0$ (fm) & 3N force
& $E_{\mathrm{MHP}}$ & $\sigma_E^2$
& $E_{\mathrm{GFMC}}$ & $E_{\mathrm{AFDMC}}$ \\
\hline
$^{3}$H  & AV6$'$  & \na & None             & $-7.963(1)$   & 0.672 & $-7.96(1)$  & $-7.93(2)$   \\
         & AV8$'$  & \na & None             & $-7.771(1)$   & 1.29  & $-7.77(1)$\textsuperscript{a} & \na \\
         & N$^2$LO & 1.0 & None             & $-7.5420(4)$  & 0.7   & $-7.55(1)$  & $-7.54(4)$   \\
         & N$^2$LO & 1.0 & $E_{\mathbb{1}}$ & $-8.3954(4)$  & 1.55  & \na         & $-8.311(64)$ \\
         & N$^2$LO & 1.0 & $E_\tau$         & $-8.3841(6)$  & 1.43  & $-8.34(1)$  & $-8.328(72)$ \\
         & N$^2$LO & 1.2 & $E_{\mathbb{1}}$ & $-8.3466(4)$  & 0.70  & \na         & $-8.266(36)$ \\
         & N$^2$LO & 1.2 & $E_\tau$         & $-8.3817(2)$  & 0.54  & $-8.35(4)$  & $-8.270(45)$ \\
\hline
$^{3}$He & AV6$'$  & \na & None             & $-7.311(1)$   & 1.52  & $-7.31(1)$  & $-7.35(2)$   \\
         & AV8$'$  & \na & None             & $-7.131(1)$   & 2.45  & $-7.12(1)$\textsuperscript{a} & \na \\
         & N$^2$LO & 1.0 & None             & $-6.8658(5)$  & 0.8   & $-6.78(1)$  & $-6.89(5)$   \\
         & N$^2$LO & 1.0 & $E_{\mathbb{1}}$ & $-7.6961(3)$  & 1.07  & \na         & $-7.646(64)$ \\
         & N$^2$LO & 1.0 & $E_\tau$         & $-7.6865(6)$  & 1.47  & $-7.65(2)$  & $-7.551(78)$ \\
         & N$^2$LO & 1.2 & $E_{\mathbb{1}}$ & $-7.6396(3)$  & 0.54  & \na         & $-7.691(54)$ \\
         & N$^2$LO & 1.2 & $E_\tau$         & $-7.6826(2)$  & 0.33  & $-7.63(4)$  & $-7.643(36)$ \\
\hline
$^{4}$He & AV6$'$  & \na & None             & $-26.157(1)$  & 4.88  & $-26.15(2)$ & $-26.31(4)$  \\
         & AV8$'$  & \na & None             & $-25.182(1)$  & 10.2  & $-25.14(1)$ & $-24.5(6)$   \\
         & NLO     & 1.0 & None             & $-21.594(3)$  & 57.9  & $-21.56(1)$ & \na          \\
         & NLO     & 1.2 & None             & $-23.093(2)$  & 7.9   & $-22.94(6)$ & \na          \\
         & N$^2$LO & 1.0 & None             & $-23.842(3)$  & 19.0  & $-23.72(1)$ & $-23.96(8)$  \\
         & N$^2$LO & 1.0 & $E_{\mathbb{1}}$ & $-28.517(3)$  & 32.4  & $-28.30(1)$ & $-28.19(14)$ \\
         & N$^2$LO & 1.0 & $E_\tau$         & $-28.459(2)$  & 32.2  & $-28.30(1)$ & $-27.64(13)$ \\
         & N$^2$LO & 1.2 & None             & $-24.994(1)$  & 5.41  & $-24.86(1)$ & $-25.17(5)$  \\
         & N$^2$LO & 1.2 & $E_{\mathbb{1}}$ & $-28.451(1)$  & 9.06  & $-28.30(1)$ & $-28.340(65)$ \\
         & N$^2$LO & 1.2 & $E_\tau$         & $-28.442(1)$  & 9.05  & $-28.30(1)$ & $-28.373(79)$ \\
\hline
$^{6}$Li & N$^2$LO & 1.0 & None             & $-26.201(7)$  & 273   & \na         & $-25.5(4)$          \\
         & N$^2$LO & 1.0 & $E_{\mathbb{1}}$ & $-31.685(7)$  & 1014  & \na         & $-30.7(4)$   \\
         & N$^2$LO & 1.0 & $E_\tau$         & $-31.970(10)$ & 1118  & \na         & $-31.5(5)$   \\
         & N$^2$LO & 1.2 & None             & $-27.572(4)$  & 154   & \na         & $-27.0(2)$          \\
         & N$^2$LO & 1.2 & $E_{\mathbb{1}}$ & $-31.035(5)$  & 388   & \na         & $-29.9(4)$   \\
         & N$^2$LO & 1.2 & $E_\tau$         & $-32.936(10)$ & 788   & \na         & $-32.3(3)$   \\
\end{tabular}
\end{ruledtabular}

\par\medskip
\begin{minipage}{\linewidth}
\footnotesize
\textsuperscript{a}The AV8$'$ GFMC energies for $^{3}$H and $^{3}$He
were calculated in this work with the finite-size $pp$ Coulomb
interaction. Using an isoscalar Coulomb interaction, Pieper \emph{et al.}
obtained $-7.76(1)$~MeV for $^{3}$H and $-7.02(1)$~MeV for $^{3}$He
(see Table~II of Ref.~\cite{Pieper:2001ap}).

\par\smallskip
\textit{Sources.} Chiral GFMC energies without 3N forces are from Tables~I--III of Ref.~\cite{Lynn:2014zia}. Those with the $E_\tau$ 3N
force are from Ref.~\cite{Lynn:2015jua} and are listed in Table~VII of Ref.~\cite{Lonardoni:2018nob}. We obtained the $^{4}$He GFMC energies with the $E_{\mathbb{1}}$ 3N force through private
communication. Chiral AFDMC benchmarks are reported in Fig.~5 and Tables~VII--IX
of Ref.~\cite{Lonardoni:2018nob}. Published GFMC benchmarks for AV6$'$ and AV8$'$ are given in Ref.~\cite{Wiringa:2002ja} and its
\href{https://www.phy.anl.gov/theory/research/fewbody/avxp_results.html}{accompanying numerical table}.
We recomputed the AV6$'$ and AV8$'$ AFDMC energies with the code version used in Ref.~\cite{Gnech:2024qru}.
\end{minipage}
\end{table*}

\begin{table}[htbp]
\caption{Point-nucleon and point-proton mean-square radii with the MHP
ansatz, measured from the center of mass, in fm$^2$. Rows follow the
order of Table~\ref{tab:nuclei-comparison}.}
\label{tab:nuclei-diagnostics}
\small
\begin{ruledtabular}
\begin{tabular}{cccccc}
Nucleus & Interaction & $R_0$ (fm) & 3N force
& $\langle r^2\rangle$ & $\langle r_p^2\rangle$ \\
\hline
$^{3}$H  & AV6$'$  & \na & None            & 2.983 & 2.632 \\
         & AV8$'$  & \na & None            & 3.063 & 2.689 \\
         & N$^2$LO & 1.0 & None            & 3.155 & 2.751 \\
         & N$^2$LO & 1.0 & $E_{\mathbb 1}$ & 2.903 & 2.553 \\
         & N$^2$LO & 1.0 & $E_\tau$        & 2.901 & 2.548 \\
         & N$^2$LO & 1.2 & $E_{\mathbb 1}$ & 2.871 & 2.522 \\
         & N$^2$LO & 1.2 & $E_\tau$        & 2.893 & 2.544 \\
\hline
$^{3}$He & AV6$'$  & \na & None            & 3.119 & 3.323 \\
         & AV8$'$  & \na & None            & 3.198 & 3.412 \\
         & N$^2$LO & 1.0 & None            & 3.309 & 3.544 \\
         & N$^2$LO & 1.0 & $E_{\mathbb 1}$ & 2.970 & 3.162 \\
         & N$^2$LO & 1.0 & $E_\tau$        & 3.009 & 3.209 \\
         & N$^2$LO & 1.2 & $E_{\mathbb 1}$ & 2.956 & 3.150 \\
         & N$^2$LO & 1.2 & $E_\tau$        & 2.958 & 3.149 \\
\hline
$^{4}$He & AV6$'$  & \na & None            & 2.142 & 2.149 \\
         & AV8$'$  & \na & None            & 2.225 & 2.232 \\
         & NLO     & 1.0 & None            & 2.506 & 2.516 \\
         & NLO     & 1.2 & None            & 2.337 & 2.347 \\
         & N$^2$LO & 1.0 & None            & 2.322 & 2.329 \\
         & N$^2$LO & 1.0 & $E_{\mathbb 1}$ & 2.063 & 2.070 \\
         & N$^2$LO & 1.0 & $E_\tau$        & 2.061 & 2.067 \\
         & N$^2$LO & 1.2 & None            & 2.187 & 2.196 \\
         & N$^2$LO & 1.2 & $E_{\mathbb 1}$ & 1.938 & 1.944 \\
         & N$^2$LO & 1.2 & $E_\tau$        & 2.039 & 2.046 \\
\hline
$^{6}$Li & N$^2$LO & 1.0 & None            & 7.767 & 7.805 \\
         & N$^2$LO & 1.0 & $E_{\mathbb 1}$ & 5.573 & 5.597 \\
         & N$^2$LO & 1.0 & $E_\tau$        & 5.417 & 5.447 \\
         & N$^2$LO & 1.2 & None            & 6.913 & 6.949 \\
         & N$^2$LO & 1.2 & $E_{\mathbb 1}$ & 5.746 & 5.773 \\
         & N$^2$LO & 1.2 & $E_\tau$        & 4.639 & 4.665 \\
\end{tabular}
\end{ruledtabular}
\end{table}

\begin{table}[htbp]
\caption{Cross-check of the Hamiltonian implementation: energy per
neutron of the plane-wave Slater determinant for 14 neutrons with
AV6$'$, evaluated independently with the MHP and AFDMC codes, without
and with interactions with the nearest periodic images. $T/N$ is the
exact kinetic energy of the determinant, which does not depend on the
images, and $\langle V\rangle/N=E/N-T/N$. Uncertainties are
statistical.}
\label{tab:neutron-plane-waves}
\small
\begin{ruledtabular}
\begin{tabular}{cccccc}
& & \multicolumn{2}{c}{MHP} & \multicolumn{2}{c}{AFDMC} \\
\cline{3-4}\cline{5-6}
$\rho$ (fm$^{-3}$) & $T/N$ & $E/N$ & $\langle V\rangle/N$
& $E/N$ & $\langle V\rangle/N$ \\
\hline
\multicolumn{6}{l}{\textit{Without periodic images}} \\
0.04 & 14.118 & 12.957(24) & $-1.161(24)$ & 12.908(23) & $-1.210(23)$ \\
0.08 & 22.411 & 22.408(32) & $-0.003(32)$ & 22.470(28) & $+0.058(28)$ \\
0.12 & 29.367 & 32.278(40) & $+2.911(40)$ & 32.213(35) & $+2.845(35)$ \\
0.16 & 35.576 & 42.599(46) & $+7.023(46)$ & 42.596(38) & $+7.020(38)$ \\
\hline
\multicolumn{6}{l}{\textit{With periodic images}} \\
0.04 & 14.118 & 12.798(11) & $-1.320(11)$ & 12.777(23) & $-1.341(23)$ \\
0.08 & 22.411 & 21.760(16) & $-0.651(16)$ & 21.835(28) & $-0.577(28)$ \\
0.12 & 29.367 & 30.609(20) & $+1.241(20)$ & 30.618(35) & $+1.251(35)$ \\
0.16 & 35.576 & 39.596(23) & $+4.020(23)$ & 39.580(38) & $+4.004(38)$ \\
\end{tabular}
\end{ruledtabular}
\end{table}

\begin{table}[htbp]
\caption{Energy per neutron and energy variance for 14 neutrons with
AV6$'$, without and with interactions with the nearest periodic
images. PW denotes the plane-wave determinant
(Table~\ref{tab:neutron-plane-waves}). Without images, the MHP and
MPNN results are averages over the trailing steps of runs of 3000
optimization steps. With
images, the MHP and MPNN results are averages over the last 300 of
500 annealing steps. Uncertainties on MHP and MPNN energies are block
errors over these steps and measure the stability of the optimization
rather than independent-sample uncertainties; uncertainties on PW and
AFDMC energies are statistical.}
\label{tab:neutron-matter}
\small
\begin{ruledtabular}
\begin{tabular}{ccccccc}
& & & \multicolumn{2}{c}{MHP} & \multicolumn{2}{c}{MPNN} \\
\cline{4-5}\cline{6-7}
$\rho$ (fm$^{-3}$) & PW & AFDMC & $E/N$ & $\sigma_E^2$ & $E/N$ & $\sigma_E^2$ \\
\hline
\multicolumn{7}{l}{\textit{Without periodic images}} \\
0.04 & 12.957(24) & 6.7337(31)  & 6.8110(14)        & 647  & 6.8901(21)  & 1100 \\
0.08 & 22.408(32) & 10.4076(36) & 10.5837(17) & 1501 & 10.7215(52) & 2504 \\
0.12 & 32.278(40) & 14.0800(52) & 14.2897(34)       & 2467 & 14.4945(52) & 3967 \\
0.16 & 42.599(46) & 18.1282(53) & 18.4464(52)       & 3843 & 18.6986(33) & 5936 \\
\hline
\multicolumn{7}{l}{\textit{With periodic images}} \\
0.04 & 12.798(11) & 6.6098(24)  & 6.6808(18)  & 637  & 6.7742(21)  & 1140 \\
0.08 & 21.760(16) & 9.7798(31)  & 9.9229(13)  & 1409 & 10.0871(20) & 2471 \\
0.12 & 30.609(20) & 12.4960(40) & 12.7009(32) & 2392 & 12.9051(57) & 3858 \\
0.16 & 39.596(23) & 15.1386(52) & 15.4224(33) & 4102 & 15.6840(80) & 5511 \\
\end{tabular}
\end{ruledtabular}
\end{table}

\begin{table}[htbp]
\caption{Energy per neutron and energy variance for 14 neutrons with
AV8$'$, including interactions with the nearest periodic images. PW
denotes the plane-wave determinant. AFDMC results are given with the
constrained-path approximation (CP) and after releasing the
constraint (unconstrained). MHP and MPNN energies are evaluations
with frozen parameters. All uncertainties are statistical.}
\label{tab:neutron-matter-av8-images}
\small
\begin{ruledtabular}
\begin{tabular}{cccccccc}
& & \multicolumn{2}{c}{AFDMC} & \multicolumn{2}{c}{MHP} & \multicolumn{2}{c}{MPNN} \\
\cline{3-4}\cline{5-6}\cline{7-8}
$\rho$ (fm$^{-3}$) & PW & CP & Unconstrained
& $E/N$ & $\sigma_E^2$ & $E/N$ & $\sigma_E^2$ \\
\hline
0.04 & 12.798(11) & 6.7258(20) & 6.359(38) & 6.2430(21)  & 1341 & 6.4011(38)  & 2449  \\
0.08 & 21.760(16) & 9.9027(29) & 8.85(11)  & 8.8008(34)  & 3405 & 9.0632(44)  & 5130  \\
0.12 & 30.609(20) & 12.661(4)  & 10.77(16) & 10.8192(44) & 6310 & 11.2210(54) & 9159  \\
0.16 & 39.596(23) & 15.395(4)  & 12.36(40) & 12.7410(56) & 9838 & 13.2838(67) & 13910 \\
\end{tabular}
\end{ruledtabular}
\end{table}

\begin{table}[htbp]
\caption{Energy per neutron and energy variance for 14 neutrons with
the chiral N$^2$LO two-nucleon interaction at two cutoffs, without 3N
forces, including interactions with the nearest periodic images. PW
denotes the plane-wave determinant. AFDMC results use the
constrained-path approximation (CP).}
\label{tab:neutron-matter-n2lo-images}
\small
\begin{ruledtabular}
\begin{tabular}{ccccccccc}
& \multicolumn{4}{c}{$R_0=1.0$ fm} & \multicolumn{4}{c}{$R_0=1.2$ fm} \\
\cline{2-5}\cline{6-9}
$\rho$ (fm$^{-3}$) & PW & AFDMC & MHP $E/N$ & $\sigma_E^2$
& PW & AFDMC & MHP $E/N$ & $\sigma_E^2$ \\
\hline
0.04 & 8.0142(46)  & 6.3826(27)  & 6.3284(19)  & 1086 & 7.3768(24)  & 6.2496(17)  & 6.2506(14)  & 636  \\
0.08 & 11.7959(63) & 9.1327(39)  & 8.9611(29)  & 2676 & 10.1005(31) & 8.6224(34)  & 8.5910(21)  & 1417 \\
0.12 & 15.1264(79) & 11.3835(42) & 10.9972(37) & 4432 & 11.9849(38) & 10.1764(44) & 10.1066(28) & 2343 \\
0.16 & 18.3301(92) & 13.5336(65) & 12.9063(47) & 6669 & 13.4121(43) & 11.3453(49) & 11.1941(32) & 3208 \\
\end{tabular}
\end{ruledtabular}
\end{table}

\end{document}